\documentclass[17pt]{extarticle}
\usepackage{graphicx} 
\usepackage{amsmath}
\usepackage{amssymb} 
\usepackage[a4paper,margin=2cm]{geometry}
\usepackage{multirow}
\usepackage{microtype} 
\numberwithin{equation}{section} 
\usepackage{appendix}

\newcommand{\ba}{\begin{array}}
\newcommand{\ea}{\end{array}}
\newcommand{\bd}{\begin{displaymath}}
\newcommand{\ed}{\end{displaymath}}
\newcommand{\beq}{\begin{equation}}
\newcommand{\eeq}{\end{equation}}
\newcommand{\bea}{\begin{eqnarray}}
\newcommand{\eea}{\end{eqnarray}}
\newcommand{\bit}{\begin{itemize}}
\newcommand{\eit}{\end{itemize}}

\newcommand{\nn}{\nonumber}

\title{\Large Zombie Dark Matter as the Origin of the KM3-230213A UHE Neutrino Event:\\[4pt]\large A Multi-Messenger Analysis with LHAASO Gamma-Ray Constraints}
\author{Guo-Li Liu\footnote{Corresponding author, e-mail: guoliliu@zzu.edu.cn}, Fei Wang \footnote{Corresponding author, e-mail: feiwang@zzu.edu.cn} \\
{\small School of Physics, Zhengzhou University, Zhengzhou 450001, China}}

\date{Nov. 2026}

\begin{document}

\maketitle

\begin{abstract}
The record-breaking detection of the ultra-high-energy (UHE) neutrino event KM3-230213A, with a reconstructed energy of $E_\nu \simeq 220^{+570}_{-110}$~PeV by the KM3NeT/ARCA telescope, represents the most energetic astrophysical neutrino candidate ever observed. In this work, we investigate whether this event can originate from the decay of super-heavy dark matter (SHDM) in the Zombie dark matter framework---a novel thermal freezeout mechanism that naturally produces SHDM masses up to $10^9$~GeV without violating the unitarity bound. We compute the expected prompt gamma-ray flux from Galactic halo decays of Zombie dark matter and confront it with the latest per-bin diffuse gamma-ray measurements of the LHAASO-Km$^2$A experiment, incorporating for the first time the energy-dependent geometric acceptance efficiency $\omega(\delta)$ of LHAASO and the corresponding $\mathcal{D}$-factors for both cuspy (gNFW) and cored (Burkert) Galactic dark matter density profiles. For the phenomenologically preferred $\tau^+\tau^-$ decay channel at the benchmark mass $m_{\rm DM} = 3\times10^8$~GeV, we derive a 95\% CL lower bound on the dark matter lifetime of $\tau_{\rm DM} \gtrsim (5.4 \pm 2.2)\times10^{26}$~s from the per-bin LHAASO data, where the uncertainty reflects the $2\sigma$ variation in the $\mathcal{D}$-factor. The lifetime at which a single KM3-230213A event is expected, computed with the same density normalization, is $\tau_{\rm DM}\simeq(1.5\pm0.6)\times10^{29}$~s, more than two orders of magnitude \emph{above} the gamma-ray bound. The diffuse gamma-ray data therefore do not constrain the Zombie $\tau^+\tau^-$ channel, and the viable parameter space is set entirely by the neutrino observation. Hadronic decay channels ($b\bar{b}$), included as phenomenological benchmarks, are more severely constrained. Our results demonstrate that, contrary to what a comparison of lifetime scales alone would suggest, the Zombie dark matter parameter space around $m_{\rm DM}\sim3\times10^8$~GeV is not constrained by the present diffuse gamma-ray data, and that the neutrino observation is the only handle on it at this mass. Closing the remaining factor of $\sim10^2$ in sensitivity, rather than a factor of order unity, is what an indirect gamma-ray detection of this scenario would require.
\end{abstract}

\section{Introduction}
Dark matter (DM) constitutes approximately $26\%$ of the Universe’s energy budget, yet its particle nature remains one of the most profound open questions in modern physics. While its gravitational effects are well-established through galactic rotation curves, gravitational lensing, and cosmic microwave background anisotropies, the non-gravitational interactions of DM continue to elude direct detection \cite{0404175, 2104.07634}. Among the various strategies to probe DM particles,  indirect detection searches play a central role by seeking the Standard Model (SM) byproducts of DM annihilation or decay in astrophysical environments \cite{0002126,silk-2012-dm,Chianese-1607.05283,Chianese-1907.11222,Chianese-2103.03254,Chianese-2108.01678,2205.03416}.

Motivated by the absence of clear signals from DM particles in the GeV–TeV mass range, increasing attention has shifted toward scenarios with super-heavy dark matter (SHDM) that can decay on cosmological timescales \cite{Chung-9802238,Kolb-9810361,Kannike-1605.09378,Kolb-1708.04293,Kim-1906.00981,Dudas-2003.02846,Hambye-2003.04936}. In such models, the DM lifetime is much longer than the age of the Universe ($\tau_{\mathrm{DM}} \gg \tau_{\mathrm{Universe}}$), ensuring consistency with cosmological and astrophysical observations, while rare decay events can still produce observable fluxes of SM particles, notably cosmic rays, high-energy neutrinos, and ultra-high-energy (UHE) gamma rays \cite{Murase-1206.2595,Esmaili-1205.5281,Esmaili-1308.1105,Esmaili-1505.06486,Murase-1503.04663,Cohen-1612.05638,Kalashev-1606.07354,Aartsen-1804.03848,Ishiwata-1907.11671,Dekker-1910.12917,cao-2210.15989,Murase-2504.15272,Roccamora-2509.09609}. 

In 2023, the KM3NeT/ARCA Cherenkov neutrino telescope 
detected a cosmic neutrino event, designated {\it  KM3-230213A}, with the arriving direction at $RA=94.3^\circ$, $dec.=-7.8^\circ$, $MJD=59988.0533299$ and a reconstructed energy of approximately $220^{+570}_{-110}$ PeV, which is nearly an order of magnitude more energetic than the highest-energy neutrino in IceCube’s catalog \cite{Aiello-2025,KM3NeT-2025}. 
The null detection of similar events in IceCube's larger exposure imposes additional constraints on the diffuse flux \cite{Aloisio-2508.08779}. Those bounds are not used as an independent input here: our neutrino constraint is derived from the KM3-230213A event itself, and the comparison with the IceCube-driven limits is left to Sec.~\ref{Discussion}, where the two lifetime scales are juxtaposed.
This detection has sparked intense interest and has been proposed to originate from the decay of super-heavy dark matter in several recent studies \cite{Kohri-2503.04464,Aloisio-2508.08779,Jho-2503.18737,Borah-2503.00097,Barman-2504.01447,Khan-2504.16040,Boehm-2509.07982,Dubey-2509.08039,Batista-2110.10074}. In particular, Ref.~\cite{Kohri-2503.04464} explored a minimal scenario where SHDM decays to a neutrino and a SM Higgs boson, deriving constraints on the DM lifetime as a function of DM mass, and found a mass range of $1.5 \times 10^8$ GeV to $5.2 \times 10^9$ GeV consistent with the event.

However, SHDM's decays generically produce UHE gamma rays in subsequent cascades or via electroweak radiation. These gamma rays, originating from prompt decays in the Galactic halo, provide a powerful complementary probe that can  constrain the same SHDM parameter space. The Large High Altitude Air Shower Observatory (LHAASO), located at 4,410 m altitude in Sichuan, China, is uniquely positioned to observe UHE gamma rays above 10 TeV with unprecedented sensitivity \cite{cao-2210.15989,LHAASO-2021,LHAASO-2024,cao-2018}. Using data from the Km$^2$A subarray, LHAASO has placed stringent upper limits on the diffuse gamma-ray flux, which translate into some of the strongest constraints on the lifetime of heavy decaying DM particles \cite{cao-2210.15989,Dubey-2509.08039,Maity-2105.05680}, with PeV-scale DM requiring a lifetime of at least $\sim{\cal O}(  10^{28})$ seconds for $m_{DM} > 10^8$ GeV \cite{cao-2210.15989}.

Among various SHDM scenarios, the recently proposed Zombie dark matter framework~\cite{Outmezguine-2003.04900} stands out for its ability to generate thermally produced masses up to $10^9$~GeV without violating the perturbative unitarity bound. The key insight is that the relic abundance is set not by the standard $2\to2$ annihilation $\chi\chi\to{\rm SM}$, but by a novel ``Zombie collision'' $\chi\zeta^\dagger\to\zeta\zeta$, where $\zeta$ is a lighter co-particle carrying the opposite dark charge. Because this process depletes $\chi$ through a number-changing interaction rather than pair annihilation, the resulting relic density scales as $\Omega_\chi h^2 \propto m_\chi^{-1/2}$ instead of the standard WIMP scaling $\Omega_\chi h^2 \propto m_\chi$. This inverted mass dependence allows the thermal relic abundance to be reproduced at arbitrarily high masses, with $m_\chi \sim 10^8\text{--}10^9$~GeV being a natural outcome for ${\cal O}(0.1)$ couplings. Crucially, this mass range coincides precisely with that suggested by the KM3-230213A event, making the Zombie model a theoretically well-motivated and phenomenologically timely candidate.

In this work, we combine these two lines of inquiry. We ask the question: Can a specific SHDM candidate, the ``Zombie'' dark matter, simultaneously explain the KM3-230213A neutrino event while evading the stringent gamma-ray constraints from LHAASO? Our analysis is distinguished from previous SHDM studies in three respects: (i) it is the first to apply the Zombie dark matter framework to the KM3-230213A event; (ii) we compute for the first time the LHAASO-specific geometric acceptance efficiency $\omega(\delta)$ and the corresponding energy-dependent $\mathcal{D}$-factors; (iii) we perform a systematic comparison between the neutrino-driven lifetime requirement and the gamma-ray constraints across multiple decay channels and halo profiles.

A key subtlety, often neglected in previous SHDM analyses, is that the Galactic dark matter distribution is highly anisotropic and ground-based gamma-ray observatories have a limited field of view. In particular, LHAASO (located in the Northern Hemisphere) does not observe the Galactic Center directly. We compute the geometric acceptance efficiency $\omega(\delta)$ and incorporate it into the $\mathcal{D}$-factor calculation, following the methodology of Ref.~\cite{Chianese-2601.11703} adapted to LHAASO parameters.

The paper is organized as follows. In Section \ref{th-dm}, we describe the Zombie dark matter framework and its theoretical motivation. In  Section \ref{method-obsv}, we give the Methodology and Observational Setups for LHAASO  and its compatibility with the KM3-230213A event. 
In Section \ref{results}, the neutrino-driven lifetime requirement (Sec.~\ref{results}.1) and the gamma-ray lower bounds from LHAASO (Sec.~\ref{results}.2) are derived. In Section \ref{Discussion}, we combine these two sets of constraints, discuss the viability of the model and its future testability.
Finally, in  Section \ref{conclu}, we conclude with a discussion of the implications for future multi-messenger searches and the discovery potential of next-generation experiments.

\section{Theoretical Framework of Zombie DM}
\label{th-dm}
\subsection{Beyond the Unitarity Bound}
The conventional thermal freezeout mechanism for dark matter - the so-called Weakly Interacting Massive Particle (WIMP) paradigm - relies on $2\to 2$ annihilations $\chi \chi \to \text{SM}$ to set the relic abundance. However, this mechanism faces a fundamental limitation: for DM masses above approximately 100 TeV, the annihilation cross section required to achieve the correct relic density would violate perturbative unitarity. This is the celebrated unitarity bound on thermal DM masses \cite{Griest-1990}.

In the Zombie mechanism, $\chi$ is a fermionic (or scalar) dark matter candidate, and $\zeta$ is a lighter scalar (or fermion) that carries the opposite dark charge. The reaction $\chi\zeta^\dagger\to \zeta\zeta$ occurs via a mediator\cite{Outmezguine-2003.04900}, which determines the relic abundance. The stability of $\chi$ is ensured by a $Z_2$ symmetry that forbids its direct decay to SM particles, and is thus cosmologically long-lived, while $\zeta$ is kept in thermal equilibrium with the SM bath through gauge interactions. The hierarchy $m_\zeta<m_\chi<3m_\zeta$ keeps the Zombie collision $\chi\zeta^\dagger\to\zeta\zeta$ kinematically open while the reverse process is Boltzmann suppressed; at fixed coupling the resulting abundance scales as $\Omega_\chi h^2\propto m_\chi^{-1/2}$ (Eq.~\ref{boltz-eqn} and below), so exponentially large couplings are not required at high mass.


The freezeout process is governed by a chain of reactions:
\begin{itemize}
    \item
 $\chi \zeta^\dagger \to \zeta \zeta$ (the “Zombie collision” that depletes $\chi$)
  \item  $\zeta \zeta \leftrightarrow \text{SM}$ (maintains $\zeta$ in thermal equilibrium)
\end{itemize}
The result is a thermal relic that can naturally achieve masses up to $10^9$ GeV, exactly the range relevant for the KM3-230213A event, without violating unitarity or requiring non-standard cosmology.

\subsection{ Leptophilic Realization}

The Zombie mechanism can be realized in a {\it  leptophilic} dark sector, where $\chi$ couples predominantly to lepton families. The Lagrangian can be written as:
\beq
\mathcal{L} \supset y_\ell \, \chi \, \zeta \, \ell + \text{h.c.} 
\eeq
where $\ell$ denotes a lepton (electron, muon, or tau). This leptophilic nature is particularly attractive for explaining the UHE neutrino event, as decays of $\chi$ can produce neutrinos through leptonic cascades. 
Moreover, the leptophilic coupling suppresses hadronic gamma-ray production relative to purely hadronic DM models (though for the $\tau^+\tau^-$  channel, the suppression is only partial due to the subsequent hadronic decays of the $\tau$ leptons), potentially easing gamma-ray constraints.

The relic abundance calculation follows the Boltzmann equation
\beq
\frac{dn_{\chi}}{dt} + 3H n_{\chi} = -\langle \sigma v \rangle_{2 \to 2} \left( n_{\chi} n_{\zeta^\dagger} - n_{\chi}^{\rm eq} n_{\zeta^\dagger}^{\rm eq} \right),
\label{boltz-eqn}
\eeq
where $n_{\chi}$ and $n_{\zeta}$ are the number densities, $H$ is the Hubble parameter, and $\langle \sigma v \rangle_{2 \to 2}$ is the thermally averaged cross section for the Zombie collision. 
The coupled Boltzmann equations for $n_{\chi}$ and $n_{\zeta}$
  are given in Ref.~\cite{Outmezguine-2003.04900}. In the limit where 
$\zeta$ remains in thermal equilibrium via fast $\zeta \zeta \leftrightarrow \text{SM}$
annihilations, the $\chi$ abundance satisfies Eq.~(\\ref{boltz-eqn}).

For $m_\zeta \ll m_\chi$, the freezeout temperature is set by 
$m_\chi$, and the resultant relic density scales as 
$m_\chi^{-1/2} y_\ell^{-2}$; for $m_\chi\sim 10^9$  GeV and $y_\ell \sim 0.1$, the observed relic abundance value 
$\Omega_{\chi} h^2 \approx 0.12$ is naturally reproduced \cite{Outmezguine-2003.04900},
\beq
\Omega_{\chi} h^2 \approx 0.12 \left( \frac{10^9\,\text{GeV}}{m_{\chi}} \right)^{1/2} \left( \frac{y_\ell}{0.1} \right)^{-2}.
\eeq

\subsection{Decay Channels and Effective Operators}

The stability of $\chi$ is ensured by an exact $Z_2$ symmetry under which $\chi$ is odd and all Standard Model (SM) particles are even. However, cosmologically long-lived decays can occur through higher-dimensional operators that break $Z_2$ softly or through loop-suppressed processes involving off-shell mediators. In the minimal leptophilic realization, the dominant effective operator mediating $\chi$ decay is
\beq
\mathcal{L}_{\rm eff} \supset \frac{y_\ell^2}{M_{\rm med}^2}\, \bar\chi \, \ell \, H + {\rm h.c.},
\label{eq:eff_operator}
\eeq
where $M_{\rm med}$ is the mediator mass and $H$ is the SM Higgs doublet. After electroweak symmetry breaking, this generates decays such as $\chi \to \ell^+ \ell^- \nu$ (via an off-shell Higgs or $Z$ boson) or, when kinematically allowed, the direct two-body mode $\chi \to \ell^+ \ell^-$.

The partial decay width scales as
\beq
\Gamma(\chi \to \ell^+\ell^-) \sim \frac{y_\ell^4}{16\pi^3} \frac{m_\chi^5}{M_{\rm med}^4},
\label{eq:decay_width}
\eeq
so that lifetimes in the range $\tau_\chi \sim 10^{28}\text{--}10^{30}$~s are obtained for $m_\chi \sim 10^9$~GeV and $y_\ell \sim 0.1$ once the operator is suppressed beyond the naive estimate above, e.g.\ by the loop factors and the small $Z_2$-breaking parameters that generate it. This lifetime range is consistent with both cosmological stability requirements and the timescale implied by the KM3-230213A event.

Two remarks on the quantum numbers are in order before listing the channels. First, $\zeta$ carries a dark charge opposite to that of $\chi$; consequently the leptophilic vertex of Sec.~\ref{th-dm}.2 does \emph{not} induce the two-body decay $\chi\to\zeta\ell$, which is forbidden by dark-charge conservation. The leading $\chi$ decay therefore requires an additional dark-sector field or the soft $Z_2$ breaking encoded in Eq.~\eqref{eq:eff_operator}, and it is this breaking that controls the lifetime. Second, we do not commit to the spin of $\chi$: the spectra used below are those of the standard two-body cascades, and a scalar parent would give somewhat softer spectra, changing the derived lifetime bound only by a factor of order unity without affecting the qualitative conclusions.

We consider three representative decay channels in our analysis:
\begin{itemize}
    \item {\it Tau channel} ($\chi \to \tau^+\tau^-$): The most natural mode in the leptophilic Zombie framework, as the coupling $y_\tau$ can be enhanced relative to $y_e$ and $y_\mu$ without conflicting with low-energy constraints. The subsequent $\tau$ decays produce both neutrinos (via $\tau \to \nu_\tau X$) and gamma rays (via $\pi^0 \to \gamma\gamma$ in hadronic $\tau$ decays, with branching fraction ${\rm Br}(\tau \to {\rm hadrons}) \simeq 65\%$).
    \item {\it Neutrino channel} ($\chi \to \nu\bar\nu$): Arises from loop-level or $Z$-mediated processes. The gamma-ray signal is suppressed to electroweak bremsstrahlung levels, making this channel the most conservative from the LHAASO constraint perspective.
    \item {\it Hadronic channel} ($\chi \to b\bar{b}$): Included purely as a phenomenological benchmark. The minimal Zombie Lagrangian does not contain quark couplings; however, comparing the $b\bar{b}$ and $\tau^+\tau^-$ constraints quantifies the advantage of the leptophilic nature of the model.
\end{itemize}
We emphasize that the choice of $\tau^+\tau^-$ over $\mu^+\mu^-$ or $e^+e^-$ as the primary leptonic channel is motivated by two considerations: (i) heavier lepton flavors typically receive larger Yukawa-like couplings in UV completions; (ii) the $\tau$ channel produces a richer multi-messenger signature (both neutrinos and gamma rays), enabling the cross-check that is central to this analysis.


\section{Methodology and Observational Setups}
\label{method-obsv}
In this section, we establish the multi-messenger framework for constraining super-heavy dark matter decays with the KM3-230213A neutrino event and LHAASO gamma-ray observations. We first derive the expected neutrino flux from galactic SHDM decays and compute the number of events detectable by KM3NeT/ARCA (Sec. 3.1). We then turn to the gamma-ray counterpart: a key novelty of our analysis is the careful treatment of the LHAASO field of view and geometric acceptance efficiency, which is crucial for an accurate comparison with the anisotropic Galactic dark matter signal (Sec. 3.2). With this experimental response function in hand, we compute the prompt gamma-ray flux from Zombie dark matter decays, incorporating energy spectra, halo density profiles, and photon attenuation along the line of sight (Sec. 3.3). Finally, we describe the statistical procedure used to derive 95\% CL lower bounds on the dark matter lifetime from the LHAASO diffuse gamma-ray upper limits (Sec. 3.4). This combined methodology enables a consistent comparison between the neutrino-driven lifetime requirement and the gamma-ray constraints.

\subsection{ Neutrino Flux from Galactic SHDM Decays} 

The differential neutrino flux from galactic SHDM decays is given by
\beq
\frac{d\Phi_{\nu}}{dE_{\nu}d\Omega}(E_{\nu}, b, l) = \frac{1}{4\pi m_{\mathrm{DM}} \tau_{\mathrm{DM}}} \frac{dN_{\nu}}{dE_{\nu}} \int_{0}^{\infty} \rho_{\mathrm{DM}}(r(s, b, l))\, ds 
\eeq
where $dN_{\nu}/dE_{\nu}$ is the neutrino energy spectrum per decay. For the neutrino channel $\chi \to \nu \bar \nu$, the spectrum peaks at $E_{\nu} \sim m_{\mathrm{DM}}/2$; for the benchmark mass $m_{\mathrm{DM}} = 3\times10^8$~GeV this corresponds to $\sim 150$~PeV, consistent with the observed $220^{+570}_{-110}$~PeV event (for $m_{\mathrm{DM}}\sim10^9$~GeV the peak would instead lie at $\sim500$~PeV). For comparison, the leptonic tau decay channel yields neutrinos from $\tau^\pm$ decays with a somewhat softer spectrum.

For comparison, Ref.~\cite{Kohri-2503.04464} considered a different SHDM scenario where the DM decays directly into a neutrino and a SM Higgs, yielding a monochromatic line at $E_\nu=m_{DM}/2$ in the DM rest frame. In that case, the observed spectrum would be slightly smeared by the DM velocity dispersion in the Galactic halo. In our Zombie framework the $\nu\bar\nu$ channel is likewise a two-body mode and therefore also yields a line, which we treat as Gaussian-smeared by the reconstructed energy resolution of the detector; it is the $\tau^+\tau^-$ channel, adopted here as the reference case, that produces a genuinely continuous spectrum through the leptonic cascade. The two spectral shapes are discussed below.


The all-sky neutrino flux (per flavor) from Galactic DM decay can be written as
\beq
\Phi_{\nu}(E_{\nu}) = \frac{1}{4\pi m_{\mathrm{DM}} \tau_{\mathrm{DM}}} \frac{dN_{\nu}}{dE_{\nu}} \mathcal{D}_{\mathrm{full\;sky}} 
\eeq
where $\mathcal{D}_{\mathrm{full\;sky}}$ is the full-sky $\mathcal{D}$-factor, defined as
\beq
\mathcal{D}_{\mathrm{full\;sky}} = \int_{4\pi} d\Omega \int_{0}^{\infty} \rho_{\mathrm{DM}}(r(s, b, l))\, ds 
\eeq


The number of expected neutrino events in KM3NeT/ARCA is
\beq
N_{\nu}^{\text{exp}} = T_{\text{obs}} \int dE_{\nu} \, A_{\text{eff}}(E_{\nu}) \, \frac{d\Phi_{\nu}}{dE_{\nu}} 
\eeq
where $A_{\text{eff}}(E_{\nu})$ is the effective area of KM3NeT/ARCA for neutrino detection, and $T_{\text{obs}}$ is the observation time.

\subsection{ LHAASO Field of View and Geometric Acceptance}

The Km$^2$A subarray of LHAASO at latitude $\lambda \approx 29.36^\circ$ and altitude of 4,410 metres, which is  a $1$ km$^2$ ground array consisting of 5,195 scintillation detectors and 1,171 muon detectors, is designed to detect gamma rays above 10 TeV \cite{LHAASO-2021-ICRC,LHAASO-2020}.

For our analysis, we adopt a {\it  zenith angle cut} of $\theta_m = 45^\circ$ for the Km$^2$A subarray, following the standard acceptance applied in LHAASO data analyses for gamma-ray observations \cite{cao-2210.15989}. For comparison, we also consider $\theta_m = 60^\circ$ for horizontal air shower events \cite{LHAASO-2021-ICRC}.

Following the methodology of Refs.~\cite{Chianese-2601.11703} and \cite{Sommers-0004016}, we compute the geometric acceptance efficiency $\omega(\delta)$ for LHAASO. This function quantifies the relative exposure of the detector to a circle of declination $\delta$, normalized to an ideal circumpolar source at the zenith ($\cos\theta_z = 1$).

Following the standard treatment for ground-based air-shower arrays~\cite{Sommers-0004016}, the normalized geometric acceptance efficiency for a continuously operating detector at latitude $\lambda$ with zenith angle cut $\theta_m$ is derived in Appendix~\ref{appendix:geo}. The key result is
\begin{figure}[bht]
\centering
\includegraphics[scale=0.65]{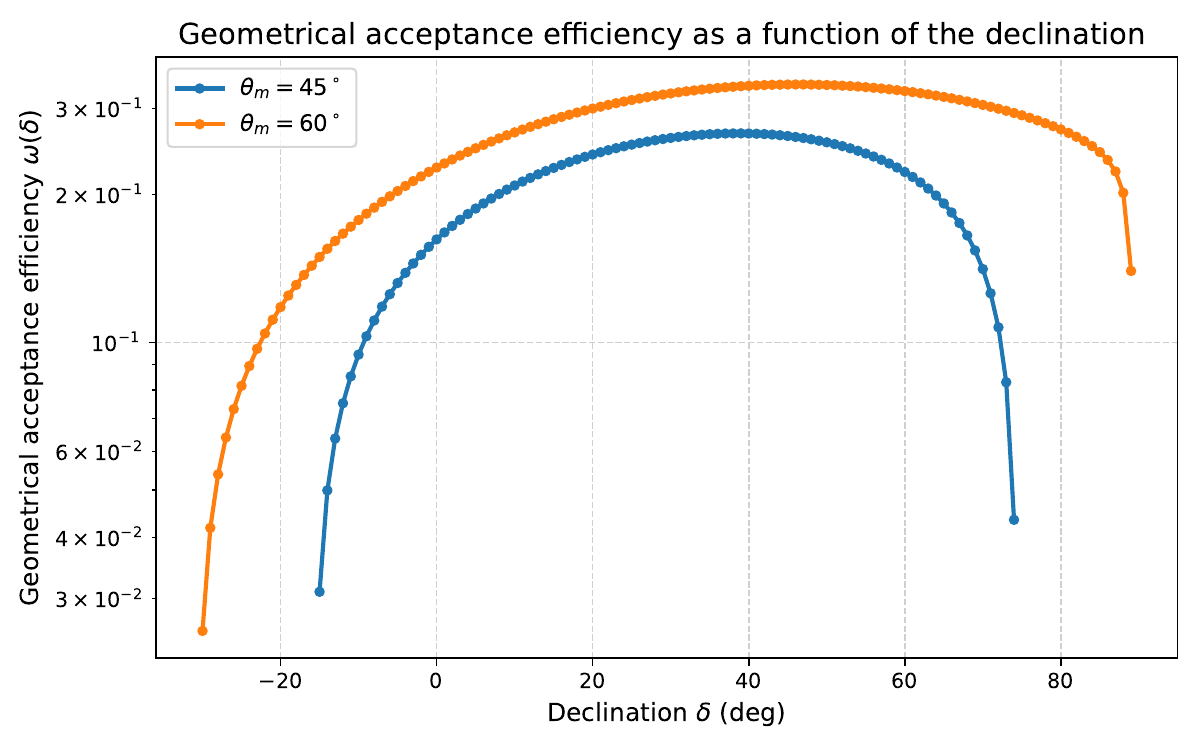}
 \caption{Geometrical acceptance efficiency $\omega(\delta)$ as a function of the declination $\delta$ for $\theta_m=45^\circ,~60^\circ$, respectively.}
\label{fig1_geo_accep_delta} 
 \end{figure}
 %
The resulting normalized geometric acceptance efficiency is
\beq
\omega(\delta) = \frac{1}{\pi} \left( \alpha_m \sin\lambda \sin\delta + \cos\lambda \cos\delta \sin\alpha_m \right),
\label{geo_accep_delta}
\eeq
where $\alpha_m = \cos^{-1}[(\cos\theta_m - \sin\lambda \sin\delta)/(\cos\lambda \cos\delta)]$ is the maximum hour angle within the field of view, with $\alpha_m=0$ for never-visible sources and $\alpha_m=\pi$ for circumpolar ones.
 \begin{figure}[bht]
\centering
\includegraphics[scale=0.65]{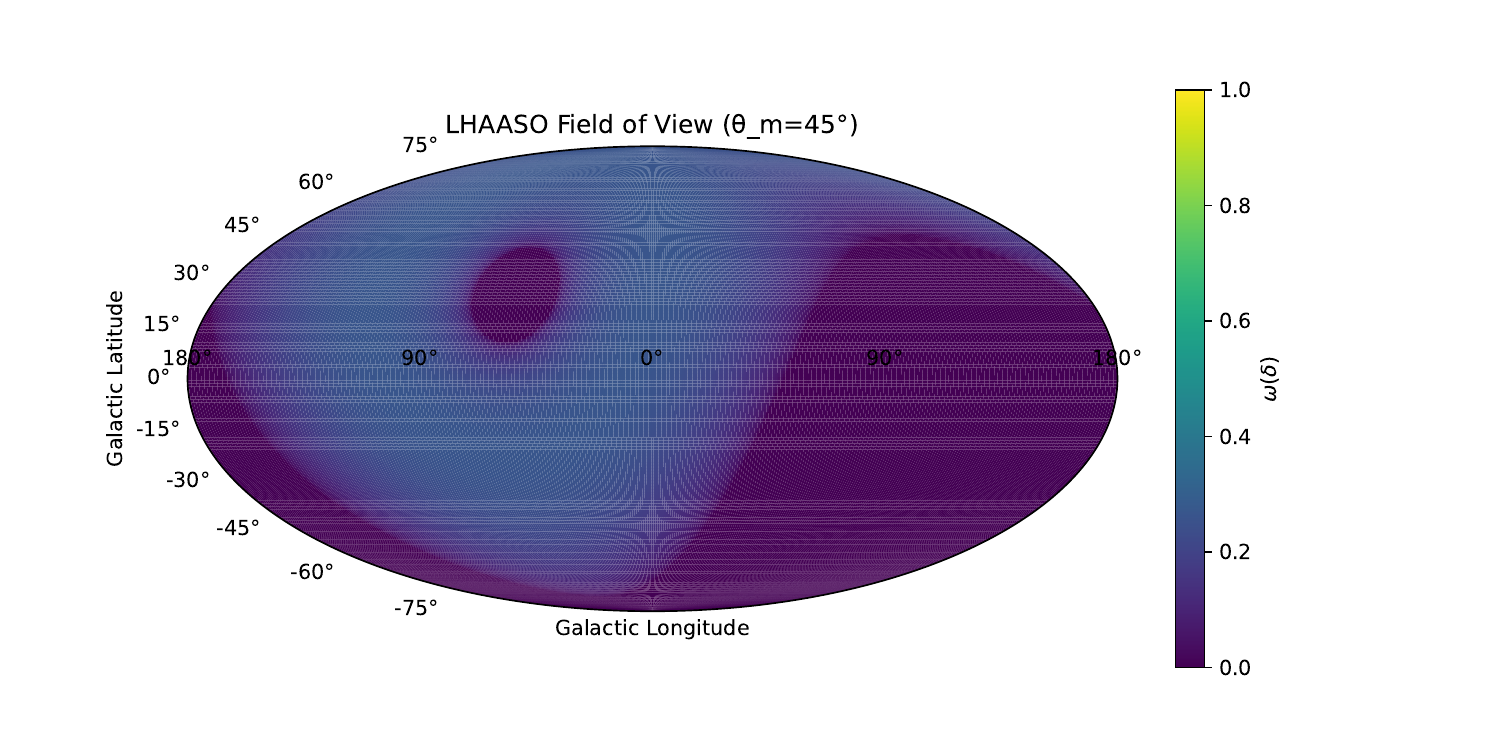}
 \caption{
Field of view of LHAASO in Galactic coordinates 
(b,l). The color scale represents the geometric acceptance efficiency 
$\omega(\delta(b,l))$ from Eq. (\ref{geo_accep_delta}). The Galactic Center 
($b=0, ~l=0$) lies outside LHAASO's accessible declination range (indicated by the dark blue region), while the Galactic halo at positive declinations is more readily observed.} 
\label{fig2_geo_accep_b_l} 
 \end{figure}

Using $\lambda = 29.36^\circ$ and $\theta_m = 45^\circ$, we can compute $\omega(\delta)$ explicitly. The declination range accessible to LHAASO is determined by the condition
\beq
\lambda - \theta_m \le \delta \le \lambda + \theta_m 
\eeq

For LHAASO, this yields
\beq
-15.64^\circ \le \delta \le 74.36^\circ 
\eeq

A source becomes circumpolar for $\delta > 90^\circ - \lambda \approx 60.6^\circ$, but because of the finite zenith-angle cut the acceptance never reaches unity: $\omega(\delta)$ peaks at $\approx 0.26$ near $\delta \simeq \lambda$ and vanishes at the edges $\delta = \lambda \pm \theta_m$ of the accessible range (Table~\ref{table_1_GAE}). For all declinations of interest (including the Galactic Center region at $\delta \approx -29^\circ$), the acceptance is well below unity.

It is important to note that the {\it  Galactic Center} has a declination $\delta_{\mathrm{GC}} \approx -29.0^\circ$, which is {\it  below the minimum accessible declination of LHAASO} ($-15.64^\circ$). This means that LHAASO does not observe the Galactic Center directly ,  a crucial difference from experiments located in the Southern Hemisphere such as the Pierre Auger Observatory ($\lambda = -35.2^\circ$) \cite{Chianese-2601.11703}. Consequently, LHAASO’s sensitivity to Galactic dark matter decay originates primarily from the {\it  Galactic halo} at positive and moderately negative declinations, rather than from the high-density central region.

Figure \ref{fig2_geo_accep_b_l} shows the same acceptance efficiency mapped onto Galactic coordinates (b,l), highlighting which regions of the Galactic halo are most accessible to LHAASO. The color gradient indicates the value of $\omega(\delta(b,l))$.

Following the methodology of Ref.~\cite{Chianese-2601.11703} adapted to LHAASO parameters, the geometric acceptance for LHAASO as a function of declination is shown in Figures~\ref{fig1_geo_accep_delta} and~\ref{fig2_geo_accep_b_l}. 

For convenience, we summarize the LHAASO geometric acceptance efficiency $\omega(\delta)$  computed from Eq. (\ref{geo_accep_delta}) for selected declinations in Table \ref{table_1_GAE}.
%
\begin{table}[hbt]
\centering
\begin{tabular}{||c|c|c||}
\hline
\hline 
 Declination $\delta$ (degrees) &$\omega(\delta)$ ($\theta_m = 45^\circ$) & $\omega(\delta)$ ($\theta_m = 60^\circ$) \\
 \hline
$-90^\circ$ (S. Celestial Pole) & 0 & 0 \\ \hline
 $-60^\circ$ & 0 & 0 \\ \hline
 $-30^\circ$ (South of GC) & 0 & 0.0257 \\ \hline
 $-15.64^\circ$ (min $\delta$) & 0 &  0.146  \\ \hline
 $0^\circ$ (Celestial Equator) & 0.162 & 0.227 \\ \hline
 $+30^\circ$ &  0.261    & 0.322 \\ \hline
 $+60^\circ$ & 0.223 &    0.325\\ \hline
 $+74.36^\circ$ (max $\delta$) & 0 & 0.292 \\ \hline
 $+90^\circ$ (N. Celestial Pole) & 0 & 0  \\ \hline
\hline
\end{tabular}
\caption{LHAASO Geometric Acceptance Efficiency. }
\label{table_1_GAE}
\end{table}

\subsection{Gamma-Ray Flux from Galactic Dark Matter Decays}

The gamma-ray spectra $dN_{\gamma}/dE_{\gamma}$ for the decay channels considered are computed using standard parametrizations.
The primary gamma-ray emission arises from final-state radiation($\tau^\pm\to\gamma+X$), neutral pion decay ($\pi^0 \to \gamma\gamma$) in hadronic cascades, and inverse Compton scattering of charged decay products.
\bit
\item {\it  Tau channel} ($\chi \to \tau^+\tau^-$): The dominant gamma-ray contribution comes from $\pi^0$ decay in the tau decay cascade, as well as final-state radiation.
\item  {\it  Neutrino channel} ($\chi \to \nu\bar{\nu}$): The gamma-ray emission is suppressed at tree level but can arise from electroweak bremsstrahlung and loop processes.
\item  {\it  Hadronic channel} ($\chi \to b\bar{b}$): The gamma-ray spectrum is dominated by $\pi^0 \to \gamma\gamma$ decays, yielding a hard spectrum extending up to $E_{\gamma} \sim m_{\mathrm{DM}}/2$.
\eit
For the leptophilic Zombie model, the tau channel is the most phenomenologically relevant, as the model naturally couples to leptons rather than quarks \cite{Outmezguine-2003.04900}.



The primary gamma-ray signal from decaying SHDM particles originates from prompt emission in the Galactic halo. The differential gamma-ray flux is given by \cite{Chianese-2601.11703}
\beq
\frac{d\Phi_{\gamma}}{dE_{\gamma}d\Omega}(E_{\gamma}, b, l) = \frac{1}{4\pi m_{\mathrm{DM}}\tau_{\mathrm{DM}}} \frac{dN_{\gamma}}{dE_{\gamma}} \int_{0}^{\infty} \rho_{\mathrm{DM}}(r(s, b, l)) e^{-\tau_{\gamma\gamma}(E_{\gamma}, s, b, l)} \, ds 
\eeq
where $dN_{\gamma}/dE_{\gamma}$ is the gamma-ray energy spectrum per decay, computed using HDMSpectra code \cite{Bauer-2007.15001} for each decay channel. The term $e^{-\tau_{\gamma\gamma}}$ accounts for gamma-ray attenuation due to photon-photon pair production on the cosmic microwave background (CMB) and galactic starlight/infrared (SL+IR) backgrounds.

\begin{figure}[bht]
\centering
\includegraphics[scale=0.65]{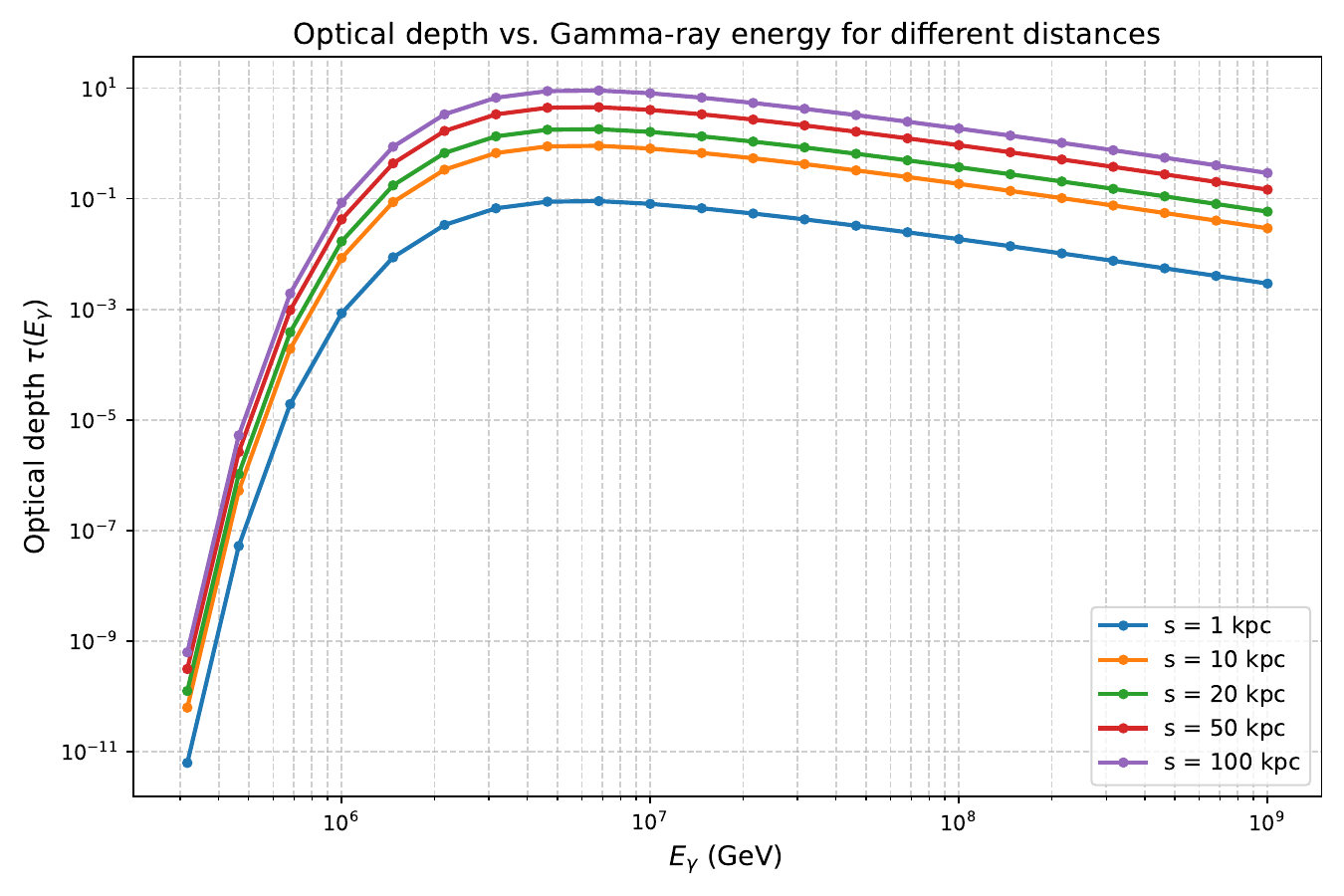}
 \caption{
 Optical depth 
$\tau_{\gamma\gamma}^{CMB}$  for photons traversing the CMB photon field, computed for different source distances 
$s$.}
\label{fig3_opt_dep} 
 \end{figure}
\begin{figure}[bht]
\centering
\includegraphics[scale=0.65]{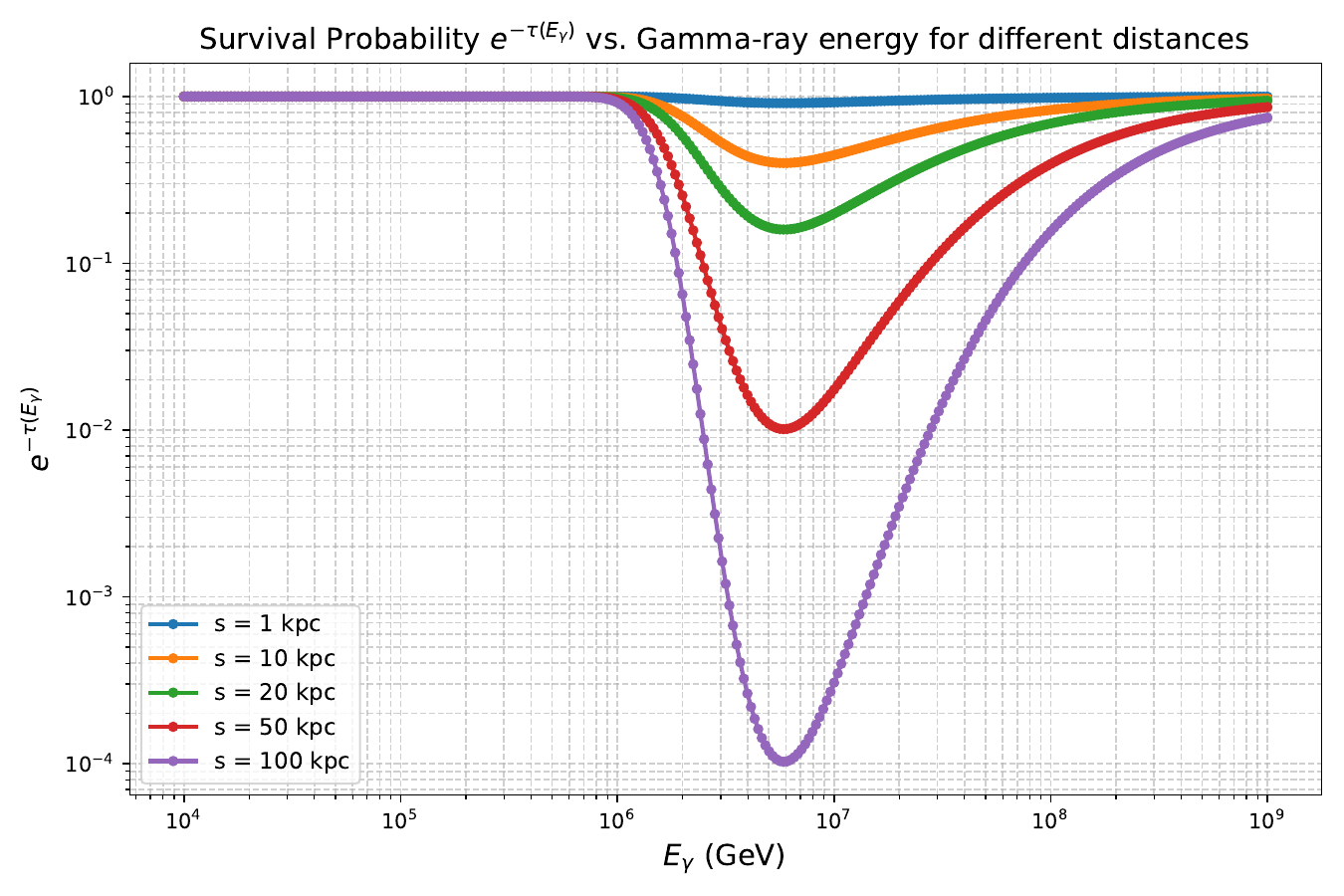}
 \caption{Transmission factor for photons traversing only the CMB photon field computed
for different distances of sources $s$. }
\label{fig4_opt_dep_exp}  \end{figure}

The optical depth $\tau_{\gamma\gamma}$ receives contributions from two components \cite{Chianese-2601.11703}
\beq
\tau_{\gamma\gamma}(E_{\gamma}, s, b, l) = \tau_{\gamma\gamma}^{\mathrm{CMB}}(E_{\gamma}, s) + \tau_{\gamma\gamma}^{\mathrm{SL+IR}}(E_{\gamma}, s, b, l).
\eeq

The CMB contribution is isotropic and analytic
\beq
\tau_{\gamma\gamma}^{\mathrm{CMB}}(E_{\gamma}, s) = \frac{4T_{\mathrm{CMB}} s}{\pi^2 E_{\gamma}^2} \int_{m_e}^{\infty} \epsilon_c^3 \sigma_{\gamma\gamma}(\epsilon_c) \ln\left(1 - e^{-\epsilon_c^2 / (E_{\gamma} T_{\mathrm{CMB}})}\right)^{-1} d\epsilon_c 
\eeq
where $T_{\mathrm{CMB}} = 2.348 \times 10^{-4}$ eV, $\epsilon_c$ is the photon center-of-momentum energy, and $\sigma_{\gamma\gamma}$ is the Breit–Wheeler pair production cross section

\beq
\sigma_{\gamma\gamma}(\epsilon_c) = \frac{\pi}{2} \frac{\alpha^2}{m_e^2} (1-\beta^2) \left[ (3-\beta^4) \ln\frac{1+\beta}{1-\beta} - 2\beta(2-\beta^2) \right] 
\eeq
with $\beta = \sqrt{1 - m_e^2/\epsilon_c^2}$ \cite{Breit-1934,Gould-1967}.

The SL+IR contribution from galactic starlight and infrared radiation fields, computed using the GALPROP framework \cite{GALPROP-code}, varies spatially and depends on the line-of-sight direction. The relative weight of the two terms is energy dependent. Pair production on the CMB, whose photon energy is $\epsilon_{\rm CMB}\simeq2.35\times10^{-4}$~eV, opens only above $E_\gamma\gtrsim1$~PeV, and it dominates over the interstellar term only for $E_\gamma\gtrsim3\times10^5$~GeV (0.3~PeV); over most of the range traversed by our signal (10~TeV--1~PeV) the interstellar starlight/infrared field is the dominant absorber. In this work we retain only $\tau_{\gamma\gamma}^{\rm CMB}$, i.e.\ we deliberately neglect the SL+IR term. Since the neglected term can only remove photons, our predicted flux at Earth, and hence the derived lower bound on $\tau_{\rm DM}$, is if anything overestimated. Evaluating the two opacities explicitly gives $\tau_{\rm SL+IR}\simeq0.01$, $0.07$ and $0.24$ at $E_\gamma=10$, $100$ and $300$~TeV for $s=10$~kpc, against $\tau_{\rm CMB}<10^{-3}$ in the same range, i.e.\ a transmission of $0.99$, $0.93$ and $0.79$ respectively; the neglected term therefore changes the bound by at most a factor of order unity in the 10--300~TeV range and by a few above 1~PeV; a complete treatment including the interstellar radiation field and the inverse-Compton secondaries of the electromagnetic cascade, as in Refs.~\cite{Boehm-2509.07982,Roccamora-2509.09609}, is expected to relax the bound correspondingly. This is the dominant systematic of the present analysis; we return to it in Sec.~\ref{Discussion}.

For a typical Galactic source at distance $s\sim 10 kpc$, the CMB optical depth becomes non-negligible only above $E_\gamma \gtrsim 10^9$ GeV (see Figure \ref{fig3_opt_dep}), and the corresponding transmission factor remains above $0.9$ for most of the LHAASO energy range (Figure \ref{fig4_opt_dep_exp}). Thus, attenuation effects do not qualitatively alter our constraints.

%
\begin{figure}[bht]
\centering
\includegraphics[scale=0.65]{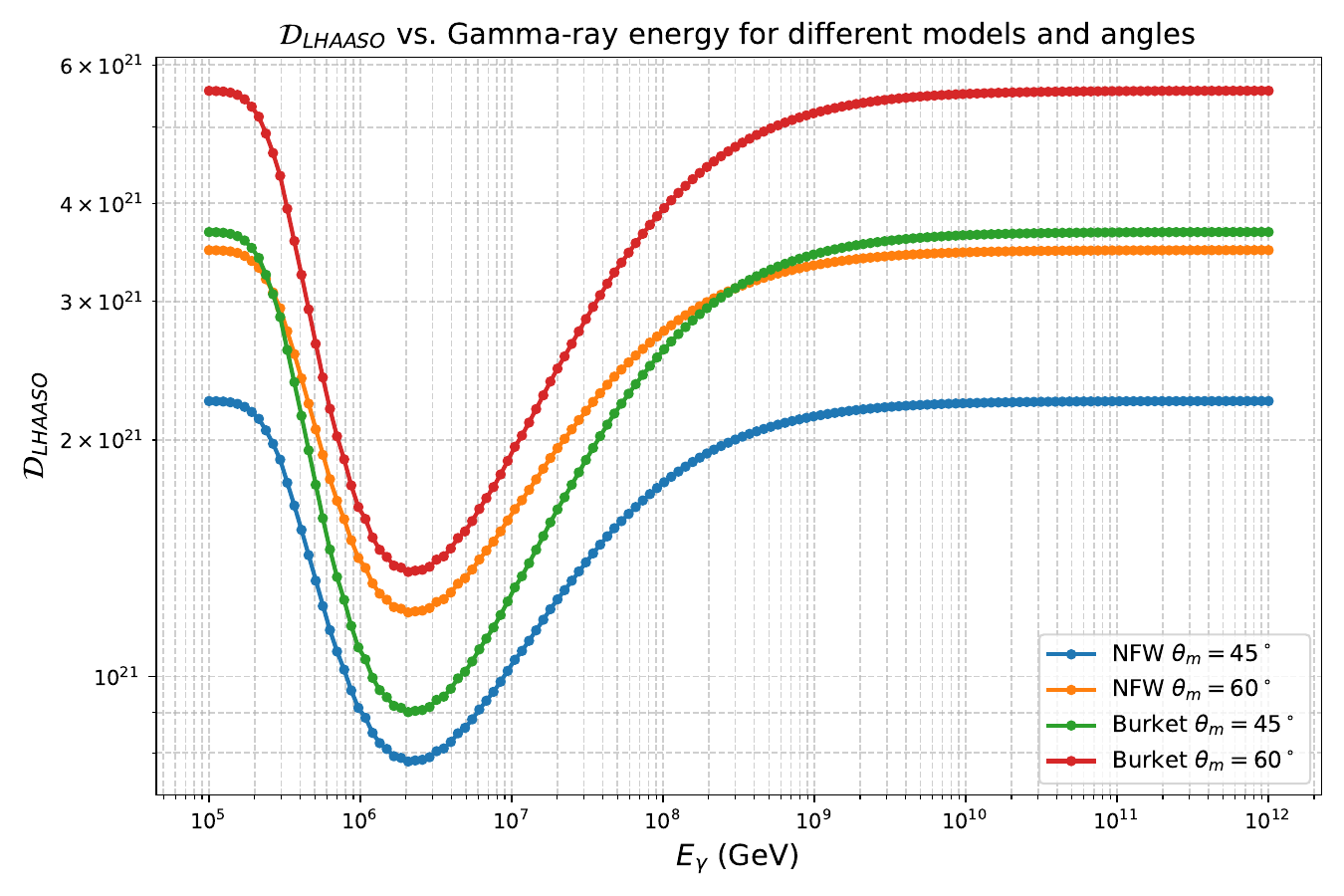}
 \caption{$\mathcal{D}$-factor as a function of the gamma-ray energy,
shown with different colors, with the
gNFW and Burkert DM profiles, respectively. The curves with distinct styles correspond to the fiducial DM profiles.}
\label{d_factor_fig5} 
 \end{figure}
 %
The angle-averaged differential photon flux, obtained by averaging the intensity over the full sky and folding in the acceptance, is written as
\beq
\frac{d\Phi_{\gamma}}{dE_{\gamma}} = \frac{\mathcal{D}_{\mathrm{LHAASO}}(E_{\gamma})}{4\pi m_{\mathrm{DM}}\tau_{\mathrm{DM}}} \frac{dN_{\gamma}}{dE_{\gamma}},
\label{pho-flux}
\eeq
where $\mathcal{D}_{\mathrm{LHAASO}}(E_{\gamma})$ is the energy-dependent $\mathcal{D}$-factor for LHAASO, defined as
\bea \nn
\mathcal{D}_{\mathrm{LHAASO}}(E_{\gamma}) &=& \frac{1}{\Delta\Omega_{\mathrm{LHAASO}}} \int_{\Delta\Omega_{\mathrm{LHAASO}}} d\Omega \int_{0}^{\infty} \rho_{\mathrm{DM}}(r(s, b, l)) \\&& 
e^{-\tau_{\gamma\gamma}(E_{\gamma}, s, b, l)} \omega_{\mathrm{LHAASO}}(\delta(b, l)) \, ds 
\eea
Here, $\Delta\Omega_{\mathrm{LHAASO}}$ is the field-of-view of LHAASO (i.e., the solid angle over which the experiment is sensitive), and $\omega_{\mathrm{LHAASO}}(\delta)$ is the geometric acceptance efficiency derived in Sec. \ref{method-obsv}.2 ( Eq. (\ref{geo_accep_delta}) and Figure \ref{fig1_geo_accep_delta}), which weights the line-of-sight integral according to the detector's exposure. It is crucial to include $\omega_{\mathrm{LHAASO}}(\delta)$ as a weighting factor, as the anisotropic gamma-ray flux from DM decay is convolved with the non-uniform response of the detector.

Using the gNFW profile ($\rho_{\odot} = 0.4$ GeV/cm$^3$, $R_s = 25$ kpc), the full-sky $\mathcal{D}$-factor is $\mathcal{D}_{\text{full-sky}} \approx 2.80 \times 10^{23}$ GeV cm$^{-2}$ at $E_{\gamma} = 10^9$ GeV (no attenuation) \cite{Chianese-2601.11703}. In the limit where gamma-ray attenuation is negligible ($E_{\gamma} \to \infty$, i.e., 
$\tau_{\gamma\gamma} \to 0$), the LHAASO $\mathcal{D}$-factor approaches a constant value, and for $\theta_m = 45^\circ$,
\beq
\mathcal{D}_{\mathrm{LHAASO}}(E_{\gamma} \to \infty) \approx 2.2416 \times 10^{21} \;\text{GeV}\,\text{cm}^{-2} 
\eeq
This is approximately a factor of $125$ smaller than the full-sky value, reflecting the limited sky coverage of LHAASO and the fact that the high-density Galactic Center region is not directly observed. The ratio of the LHAASO $\mathcal{D}$-factor to the full-sky $\mathcal{D}$-factor can be understood as follows. The accessible declination band $-15.6^\circ\lesssim\delta\lesssim74.4^\circ$ contains about $62\%$ of the sky, so the factor $\simeq125$ cannot arise from solid angle alone. It is driven mainly by the exclusion of the high-density inner Galaxy, whose declination lies outside the band, and secondarily by the $\omega(\delta)$ weighting, which suppresses the edges of the band; a drop to $\simeq0.8\%$ of the full-sky value is therefore fully consistent with astrophysical expectations. 


We consider two representative DM density profiles, {\it  generalized} {\it Navarro–Frenk–White (gNFW)} profile (cuspy) and {\it  Burkert} profile (cored) \cite{Navarro-9611107,Burkert-9504041}.

The gNFW profile is given by
\beq
\rho_{\mathrm{gNFW}}(r) = \frac{\rho_s}{(r/R_s)^{\gamma} (1 + r/R_s)^{3-\gamma}} 
\eeq
with scale radius $R_s$, scale density $\rho_s$ and inner slope $\gamma$. For our fiducial analysis we adopt the standard gNFW profile ($\gamma=1$) with $R_s=25$~kpc, and fix the normalization by requiring the local density at the solar position to be $\rho(R_\odot)=\rho_\odot=0.4$~GeV~cm$^{-3}$ at $R_\odot=8.178$~kpc \cite{Benito-1901.02460,Benito-2009.13523}; for $\gamma=1$ this corresponds to a scale density $\rho_s\simeq0.244$~GeV~cm$^{-3}$. We stress that $\rho_s$ is the \emph{scale} density and is not numerically equal to $\rho_\odot$.

The Burkert profile takes the form
\beq
\rho_{\mathrm{Burk}}(r) = \frac{\rho_c R_c^3}{(r + R_c)(r^2 + R_c^2)} 
\eeq
with core radius $R_c=25$~kpc and a scale density $\rho_c\simeq0.60$~GeV~cm$^{-3}$ fixed by the same condition $\rho(R_\odot)=0.4$~GeV~cm$^{-3}$.

For the line-of-sight integration, the galactocentric distance $r$ is expressed in terms of the line-of-sight distance $s$ and galactic coordinates $(b, l)$
\beq
r(s, b, l) = \sqrt{s^2 + R_{\odot}^2 - 2s R_{\odot} \cos b \cos l} 
\eeq
where $R_{\odot}=8.178$~kpc is the distance from the Sun to the Galactic Center \cite{Abuter-1904.05721}.

\subsection{Deriving Lifetime Limits from LHAASO Data}

LHAASO has published upper limits on the diffuse gamma-ray flux in various energy ranges \cite{cao-2210.15989,LHAASO-2021,LHAASO-2024}. In particular, the Km$^2$A subarray provides coverage from 10 TeV to approximately 1 PeV, with the 570-day analysis of Ref.~\cite{cao-2210.15989}, and its subsequent combination with the LHAASO-Km$^2$A Galactic-plane measurement and the Tibet-AS$\gamma$ off-plane limits~\cite{Dubey-2509.08039}, placing stringent constraints on the diffuse gamma-ray flux from the Galactic plane and from the region away from it \cite{cao-2210.15989,Dubey-2509.08039,Maity-2105.05680}.

The {\it  95\% confidence level upper limits} on the differential gamma-ray flux are available for several energy bins. For our analysis, we adopt the limits published by Dubey and Saha (2025), who combined the latest Tibet-AS$\gamma$ upper limits on diffuse gamma rays away from the Galactic plane with LHAASO-Km$^2$A measurements of diffuse gamma rays from the Galactic plane \cite{Dubey-2509.08039}. For energies above 100 TeV, the LHAASO Km$^2$A upper limits on the diffuse gamma-ray flux are approximately\footnote{For extragalactic contributions, see Appendix \ref{appendix}.}
\beq
\Phi_{\gamma}^{\text{upper}}(E_{\gamma}) \sim (1\text{–}5) \times 10^{-17} \left( \frac{E_{\gamma}}{100\;\text{TeV}} \right)^{-2.5} \text{GeV}^{-1} \text{cm}^{-2} \text{s}^{-1} \text{sr}^{-1} 
\eeq
for the Galactic plane region, while the extragalactic/off-plane limits are about one order of magnitude lower \cite{Dubey-2509.08039,Maity-2105.05680}.

We note explicitly how the envelope of Eq.~(\ref{pho-flux}) relates to the measurement on which it is based. The LHAASO-Km$^2$A inner-Galaxy spectrum ($15^\circ<l<125^\circ$, $|b|<5^\circ$) is a power law with index $\alpha=-2.99\pm0.04_{\rm stat}\pm0.07_{\rm sys}$, reaching $\phi\simeq2.0\times10^{-15}$~TeV$^{-1}$cm$^{-2}$s$^{-1}$sr$^{-1}$ at 80~TeV, and the outer-Galaxy spectrum has the same index with a flux smaller by a factor $\simeq2.3$~\cite{LHAASO-diffuse}. Compared with these numbers, the envelope adopted in Eq.~(\ref{pho-flux}) lies a factor $\simeq2.7$ above the measured flux at 13~TeV and a factor $\simeq20$ above it at 800~TeV, the difference growing with energy because $\alpha=-2.5$ is shallower than the measured $-2.99$. Our bounds are therefore deliberately permissive: they allow a dark-matter component several to twenty times the observed diffuse emission, and a background-subtracted fit against the per-bin LHAASO data~\cite{LHAASO-diffuse,Dubey-2509.08039} would give a correspondingly stronger limit on $\tau_{\rm DM}$.

A more quantitative estimate of the room left for a dark-matter component can be made from the measurement itself. In Ref.~\cite{LHAASO-diffuse} the hadronic (cosmic-ray plus interstellar-medium) prediction has to be scaled up by a factor $\simeq3$ for the inner Galaxy and $\simeq2$ for the outer Galaxy before it reproduces the measured diffuse emission; equivalently, the standard astrophysical prediction falls short of the data by a factor 2--3. Attributing that shortfall conservatively to an additional component, the largest flux still available to dark-matter decay in each energy bin is
\beq
\Phi^{\rm DM}_{\gamma}(E) \lesssim (1-f)\,\Phi^{\rm meas}_{\gamma}(E), \qquad f\simeq 1/3\text{--}1/2,
\eeq
i.e.\ at most $0.5$--$0.67$ times the measured flux. Compared with the envelope of Eq.~(\ref{pho-flux}), which lies $2.7$--$20$ times above the same measurement, that envelope is a factor $4$--$40$ more permissive than the flux actually available to a dark-matter component. We therefore do not rely on Eq.~(\ref{pho-flux}) to quote our limits. Instead, the bounds given in Sec.~\ref{results} are obtained by comparing the bin-integrated model flux with the bin-integrated measured flux after subtraction of the hadronic component, bin by bin and in the same units, so that the comparison is dimensionally consistent. Carrying out that closure changes the result by considerably more than the factor $4$--$40$ estimated here: it is the choice of comparing a bin-integrated model flux with a differential limit --- rather than bin-integrated with bin-integrated --- that dominates the systematic, and the limits quoted below are correspondingly weaker than those that would follow from a differential-to-differential mismatch of that kind.

Two caveats on the matching between prediction and data should be stated explicitly. First, the $\mathcal{D}$-factor of Eq.~\eqref{eq:dnu} weights the whole sky with $\omega(\delta)$, whereas the limits above are quoted separately for the Galactic-plane and off-plane regions; we therefore compare the $\omega$-weighted all-sky prediction with the Galactic-plane limit, which is the larger of the two and hence gives the more conservative bound. A fully consistent treatment would require computing $\mathcal{D}$ over each region separately. For our fiducial gNFW profile the acceptance-weighted $\mathcal{D}$ receives only $\simeq9\%$ of its value from $|b|<5^\circ$, $\simeq25\%$ from $5^\circ<|b|<20^\circ$ and $\simeq67\%$ from $|b|>20^\circ$, so the Galactic-plane limit in fact constrains only a small fraction of the predicted signal. Second, the LHAASO-Km$^2$A Galactic-plane emission is a high-significance measurement rather than a null result, so using the published limits as if the signal were absent treats an already-detected astrophysical component as background free; the size of the resulting permissiveness is estimated above. Finally, the factor-5 span of Eq.~(\ref{pho-flux}) propagates linearly into the lifetime bound, since $\tau_{\rm DM}\propto1/\Phi^{\rm upper}_{\gamma}$, and is therefore a further systematic of the same order as the $\mathcal{D}$-factor uncertainty discussed in Sec.~\ref{results}.2.

We note that the LHAASO-Km$^2$A energy resolution above 100~TeV is approximately $\Delta E/E \sim 20\%$--$30\%$~\cite{LHAASO-2020}, which is sufficient to distinguish the broad spectral features of SHDM decay from power-law astrophysical backgrounds but does not resolve narrow spectral lines. The systematic uncertainties in the flux upper limits arise primarily from the cosmic-ray background subtraction, the shower reconstruction efficiency, and the assumed primary composition. These systematics are estimated to be at the level of $\sim 20\%$--$30\%$~\cite{cao-2210.15989}, comparable to the statistical uncertainties for the current 570-day dataset. In our analysis, these effects are implicitly incorporated in the published upper limits; however, they may become the dominant source of uncertainty as statistical errors decrease with future data accumulation.


We will construct the test statistic (TS) for each DM mass and lifetime as\cite{Chianese-2601.11703}
\beq
\mathrm{TS}(m_{\mathrm{DM}}, \tau_{\mathrm{DM}}) = \sum_{i=1}^{N} \left( \frac{\Phi_{\gamma}(E_{\gamma,i} | m_{\mathrm{DM}}, \tau_{\mathrm{DM}}) - \Phi^{\mathrm{data}}_{\gamma,i}}{\sigma_i} \right)^2 
\eeq
where $\Phi_{\gamma}(E_{\gamma,i})$ is the DM-induced integral flux from Eq.~\eqref{pho-flux}, $\sigma_i$ are the published $95\%$ CL upper limits $\Phi^{\rm upper}_{\gamma,i}$, and the observed flux is taken as zero for the purpose of deriving exclusion bounds, $\Phi^{\mathrm{data}}_{\gamma,i}=0$. We deliberately do \emph{not} rescale the published limits to a $1\sigma$ error: this is the conservative choice, since converting them through $\sigma_i=\Phi^{\rm upper}_{\gamma,i}/1.96$ would tighten the resulting bound on $\tau_{\mathrm{DM}}$ by a factor $\simeq1.96$.

The 95\% CL lower bound on $\tau_{\mathrm{DM}}$ is obtained by imposing the condition
\beq
\mathrm{TS} = 2.76 
\eeq
following the profile-likelihood prescription of Ref.~\cite{Rolke-0403059}, after accounting for the positivity constraint on the signal amplitude. Since a lower limit on $\tau_{\mathrm{DM}}$ is a \emph{one-sided} bound, the threshold is set by the one-sided $95\%$ quantile of a single degree of freedom, $\mathrm{TS}=2.71$; we adopt $\mathrm{TS}=2.76$ ($\simeq1.66\,\sigma$ one-sided, i.e.\ $95.2\%$ CL), the value used in Ref.~\cite{Chianese-2601.11703}.

\section{Results}
\label{results}
In this section, we present the constraints on the Zombie dark matter lifetime derived from two complementary observational channels. We first use the KM3-230213A ultra-high-energy neutrino event to infer the lifetime required for a super-heavy dark matter particle to produce a single observable neutrino in KM3NeT/ARCA (Sec. \ref{results}.1). We then derive independent lower bounds on the lifetime from the non-observation of a diffuse gamma-ray excess in the LHAASO Km$^2$A data, considering three representative decay channels and two Galactic dark matter density profiles (Sec. \ref{results}.2). By comparing the neutrino-driven requirement with the gamma-ray constraints, we identify the parameter space where the Zombie dark matter scenario remains viable.

\subsection{
Neutrino-Driven Lifetime Requirement from the KM3-230213A Event}

The observation of a single neutrino event at a specific energy provides a {\it  lower bound} on the DM lifetime: if the DM lifetime were too short, more than one event would have been detected. Conversely, for a given DM mass, the observation of exactly one event sets constraints on the allowed lifetime.

Previous analyses have constrained the SHDM parameter space using the KM3-230213A event, finding mass ranges of $1.5 \times 10^8$ GeV to $5.2 \times 10^9$ GeV with lifetimes around $10^{29}-10^{30}$s \cite{Kohri-2503.04464,Aloisio-2508.08779}.
%
For our Zombie dark matter scenario with $m_{\mathrm{DM}} = 3\times10^8$~GeV we set the expected number of events to $N_{\nu}^{\rm exp}=1$ and invert the event-rate equation to obtain the lifetime required by the observation,
\beq
\tau_{\mathrm{DM}} \approx T_{\rm obs}\,
\frac{\mathcal{D}_{\nu}}{4\pi m_{\mathrm{DM}}}\,
\int dE_{\nu}\, A_{\mathrm{eff}}(E_{\nu})\,\frac{dN_{\nu}}{dE_{\nu}},
\label{eq:tau_estimate}
\eeq
where the relevant $\mathcal{D}$-factor is the one averaged over the full sky,
\beq
\mathcal{D}_{\nu} \equiv \frac{1}{4\pi}\int_{4\pi} d\Omega\int_0^{\infty}\rho_{\mathrm{DM}}(r(s,b,l))\,ds
= \frac{\mathcal{D}_{\mathrm{full\;sky}}}{4\pi},
\label{eq:dnu}
\eeq
since the all-sky neutrino flux of Sec.~\ref{method-obsv}.1 is averaged over the $4\pi$ of solid angle before being folded with the effective area. For the fiducial gNFW profile this gives $\mathcal{D}_{\nu}=\mathcal{D}_{\rm full\text{-}sky}/4\pi\simeq2.23\times10^{22}$~GeV~cm$^{-2}$, i.e.\ the value obtained by dividing the full-sky $\mathcal{D}$-factor of Sec.~\ref{method-obsv} by $4\pi$. The remaining inputs are:
\bit
\item an effective area of KM3NeT/ARCA~\cite{Aiello-2025,KM3NeT-2025},
\beq
A_{\mathrm{eff}}(E_{\nu}) = 1.2\times10^{9}\left[1-e^{-E_{\nu}/1.8\times10^{8}\,{\rm GeV}}\right]\;{\rm cm^{2}},
\eeq
which reaches $8.5\times10^{8}$~cm$^2$ at the reconstructed energy of the event;
\item an exposure $T_{\rm obs} = 335$~d $=2.894\times10^{7}$~s (the neutrino-side estimate uses $R_\odot=8.5$~kpc; adopting $8.178$~kpc instead changes $\mathcal{D}_\nu$ by $3\%$);
\item the $\tau^+\tau^-$ neutrino spectrum $dN_{\nu}/dE_{\nu}$ from HDMSpectra~\cite{Bauer-2007.15001}, normalised as a Gaussian centred on the reconstructed energy with a width $\sigma_\nu = 0.2\,E_{\nu}^{\rm rec}$.
\eit
Since $\sigma_\nu \ll E_{\nu}^{\rm rec}$ the energy integral is dominated by the peak and reduces to $A_{\mathrm{eff}}(E_{\nu}^{\rm rec})$ to better than $1\%$; we nevertheless evaluate it numerically. The redshift of the source is neglected, as the signal is of Galactic origin. Because $A_{\mathrm{eff}}$ rises slowly over the reconstruction range, the inferred lifetime inherits only a mild energy dependence: evaluating Eq.~(\ref{eq:tau_estimate}) at the three energies bracketing the reconstruction of the event gives the values collected in Table~\ref{tab:tau_energy}.

\begin{table}[hbt]
\centering
\begin{tabular}{||c|c|c||}
\hline
\hline
$E_{\nu}^{\rm rec}$ (PeV) & $A_{\mathrm{eff}}$ (cm$^2$) & $\tau_{\mathrm{DM}}$ ($10^{29}$~s) \\
\hline
110 & $5.49\times10^{8}$ & 0.93 \\
\hline
220 & $8.47\times10^{8}$ & 1.45 \\
\hline
790 & $1.19\times10^{9}$ & 2.03 \\
\hline
\hline
\end{tabular}
\caption{Lifetime required to produce one KM3NeT/ARCA event, evaluated at the central value and at the lower and upper edges of the reconstructed energy of KM3-230213A. The values are computed for $\mathcal{D}_\nu=2.23\times10^{22}$~GeV~cm$^{-2}$ (Eq.~\ref{eq:dnu}) and scale linearly with it.}
\label{tab:tau_energy}
\end{table}
The resulting lifetime is therefore
\beq
\tau_{\mathrm{DM}} \sim (1.5 \pm 0.6) \times 10^{29}~\text{s} \quad \text{for} \quad m_{\rm DM} = 3\times 10^8~\text{GeV},
\eeq
where the quoted range is the envelope spanned by the $^{+570}_{-110}$~PeV reconstruction of the event energy. This is a factor $\simeq3$ below the range $\tau_{\rm DM}\gtrsim(5\times10^{29}$--$1.4\times10^{30})$~s quoted by Refs.~\cite{Kohri-2503.04464,Aloisio-2508.08779}. The difference is not statistical: $\tau_\nu$ scales linearly with the Galactic $\mathcal{D}$-factor, and the quoted values refer to the full-sky normalization $\mathcal{D}_{\rm full\text{-}sky}=2.9\times10^{23}$~GeV\,cm$^{-2}$, whereas the event rate of Eq.~\eqref{eq:tau_estimate} is folded with the acceptance-averaged $\mathcal{D}_\nu=\mathcal{D}_{\rm full\text{-}sky}/4\pi$ of Eq.~\eqref{eq:dnu}. Using the full-sky value with the same effective area, exposure and spectrum gives $\tau_\nu\simeq1.8\times10^{30}$~s, the upper end of the range of Refs.~\cite{Kohri-2503.04464,Aloisio-2508.08779}. All comparisons in this paper are made within the single, acceptance-consistent normalization of Eq.~\eqref{eq:dnu}.

\paragraph{Statistical treatment of the single-event observation.}
The observation of exactly one UHE neutrino event provides information about the underlying expected event count $\lambda(\tau_{\rm DM}) \equiv N_\nu^{\rm exp}(\tau_{\rm DM})$. Under the assumption that the background is negligible in the relevant energy bin (justified given the extreme energy of KM3-230213A), the probability of observing $N_{\rm obs}=1$ event follows a Poisson distribution:
\beq
P(N_{\rm obs}=1 | \lambda) = \lambda \, e^{-\lambda}.
\label{eq:poisson}
\eeq
The maximum-likelihood estimate is $\hat\lambda = 1$, corresponding to the naive identification $\tau_{\rm DM} = \tau_{\rm ML}$ used above. However, for setting confidence intervals, one must account for the statistical fluctuation inherent in a single-event observation. Following the profile-likelihood prescription of Rolke \emph{et al.}~\cite{Rolke-0403059}, the 95\% CL interval on $\lambda$ for $N_{\rm obs}=1$ with zero background is approximately $[0.05, 3.7]$. Translating these into lifetime bounds, the allowed range for $\tau_{\rm DM}$ spans approximately a factor of $\sim 70$ around the central value. We adopt the central value $\hat\lambda=1$ for our benchmark comparison with LHAASO constraints, but note that the true lifetime could plausibly lie anywhere within this broad interval. Future observations with multiple events will dramatically shrink this uncertainty.

A crucial aspect of accurately constraining DM properties with UHE gamma-ray data is accounting for the {\it  field-of-view (FOV)} and {\it  geometric acceptance efficiency} of each experiment. As demonstrated by Ref.~\cite{Chianese-2601.11703}, this refinement has significant implications for the inferred limits on DM lifetime, particularly for anisotropic signals such as those from the Galactic halo. The LHAASO geometric acceptance $\omega(\delta)$ derived in Sec. \ref{method-obsv}.2 (see Table \ref{table_1_GAE} there) implies that the Galactic Center region is not directly observable, which we take into account in the gamma-ray constraints below.

We now turn to the complementary gamma-ray constraints from LHAASO, where the detector’s field of view plays a crucial role (Sec. \ref{results}.2).


\subsection{ Gamma-Ray Lower Bounds on Zombie Dark Matter Lifetime from LHAASO}

From Figure \ref{fig2_geo_accep_b_l} and Table \ref{table_1_GAE}, we can see that the Galactic Center ($\delta \approx -29^\circ$) falls below the minimum accessible declination for $\theta_m = 45^\circ$, but becomes partially accessible for $\theta_m = 60^\circ$ with an acceptance of only $\omega\approx0.03$--$0.04$ (Table~\ref{table_1_GAE}). This underscores the importance of using the appropriate zenith angle cut when evaluating LHAASO’s sensitivity to Galactic DM signals.

\begin{figure}[bht]
\centering
\includegraphics[width=0.98\textwidth]{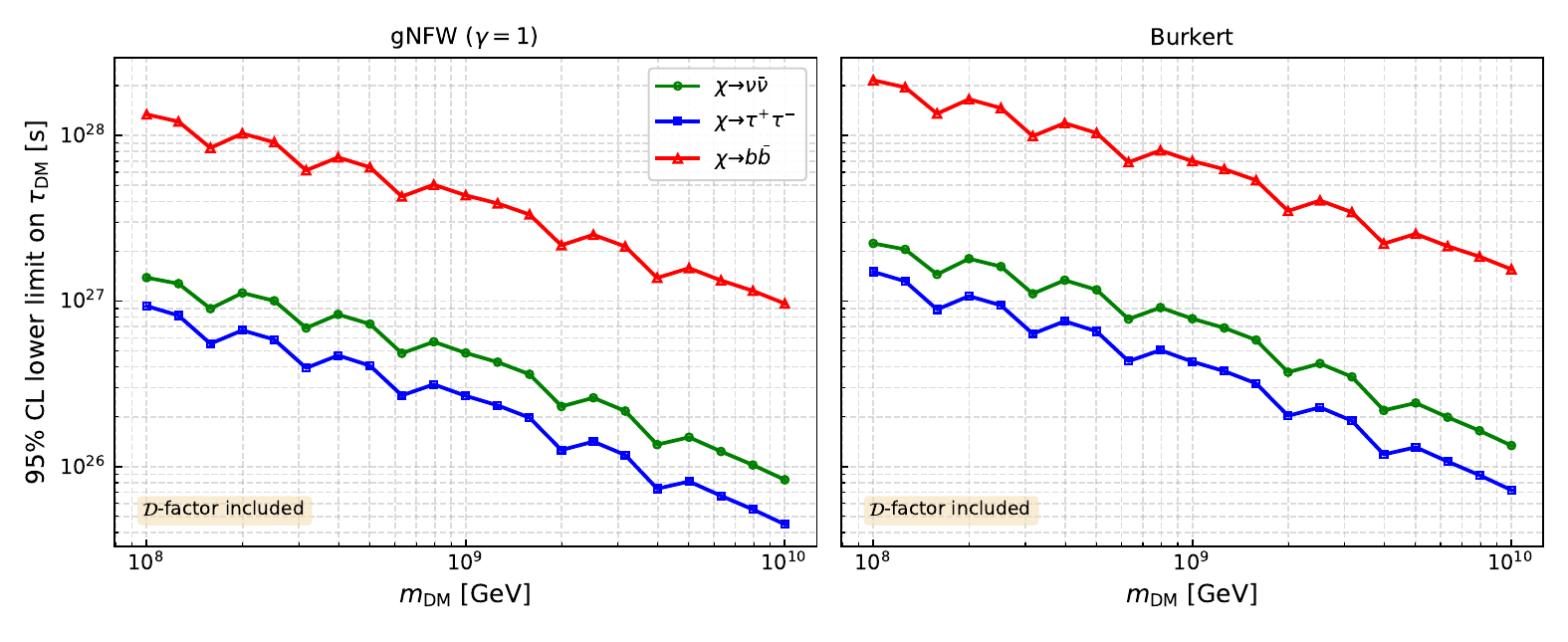}
\caption{$95\%$ CL lower limits on the lifetime of decaying DM, obtained by comparing the bin-integrated model flux with the bin-integrated LHAASO-Km$^2$A measurements of Ref.~\cite{LHAASO-diffuse} after subtraction of the hadronic component, for the channels $\chi\to\nu\bar\nu$ (circles), $\chi\to\tau^+\tau^-$ (squares) and $\chi\to b\bar b$ (triangles), and for the gNFW (left) and Burkert (right) density profiles. The curves scale linearly with the $\mathcal{D}$-factor; the $2\sigma$ uncertainty on $\mathcal{D}$ corresponds to a band from $0.59$ to $1.41$ times each curve. The residual point-to-point structure reflects the finite width of the ten LHAASO energy bins.}
\label{fig6_dmmass_min}
\end{figure}

In Figure~\ref{fig6_dmmass_min} we illustrate the 95\% CL lower bounds on the Zombie DM lifetime derived from LHAASO data for three representative decay channels: $\chi \to \nu\bar{\nu}$, $\chi \to \tau^+\tau^-$, and $\chi \to b\bar{b}$, assuming both the gNFW (cuspy) and Burkert (cored) Galactic DM density profiles. For the tau channel,  the most phenomenologically relevant for the Zombie model, the LHAASO constraints are most stringent for DM masses between $10^7$ GeV and 
$10^9$ GeV, with lower bounds on the lifetime 
depending on the DM mass and the assumed halo profile. 
  
 Figure~\ref{fig6_dmmass_min} shows that the ordering of the three channels is the same at every mass probed: the $b\bar b$ limit is the strongest, followed by $\nu\bar\nu$ and then $\tau^+\tau^-$, with no crossing between them over $10^8$--$10^{10}$ GeV. This differs from what a naive comparison of spectral hardness would suggest, because the per-bin comparison folds each spectrum into the LHAASO bins rather than comparing peak energies: the hadronic spectrum keeps a larger fraction of its photons inside the 10--800~TeV window at all masses, so it dominates throughout. The absence of a crossing also removes a feature that earlier versions of this analysis reported; it was an artefact of the placeholder decay spectra used there, which had nearly identical shapes for the two channels.
%
%

Our key findings are as follows
\bit
\item[1.] {\it  For the tau channel} (the most phenomenologically relevant for Zombie DM), the LHAASO constraints are most stringent for DM masses between $10^7$ and $10^9$~GeV, with lower bounds ranging from $\tau_{\mathrm{DM}}\gtrsim 1\times10^{25}$~s at the low-mass end to $\tau_{\mathrm{DM}}\gtrsim 5.8\times10^{26}$~s near the benchmark mass, depending on the assumed halo profile and zenith-angle cut. At the benchmark mass $m_{\mathrm{DM}} = 3\times10^8$~GeV suggested by the KM3-230213A event we obtain, for the gNFW profile and $\theta_m=45^\circ$ at 95\% CL,
\beq
\tau_{\mathrm{DM}}^{\tau\bar \tau} \gtrsim (5.4 \pm 2.2) \times 10^{26}~\text{s}.
\eeq

\item[2.] {\it  The neutrino channel} produces gamma rays only through electroweak bremsstrahlung, yet with the full electroweak corrections of the decay spectra this channel is not the least constrained one: it falls between the tau and hadronic channels. For $m_{\mathrm{DM}} = 3 \times 10^8$ GeV, we find
\beq
\tau_{\mathrm{DM}}^{\nu\nu} \gtrsim 9.6 \times 10^{26}~\text{s}, ~~~(\text{neutrino channel}) 
\eeq

\item[3.] {\it  The hadronic channel} ($b\bar{b}$) provides the strongest gamma-ray constraints, because it converts the largest fraction of the injected energy into neutral pions and hence into photons inside the LHAASO band. At the benchmark mass its limit exceeds the tau-channel one by a factor $\simeq16$, and it does so at every mass in the range probed, requiring $\tau_{\mathrm{DM}}^{b \bar b} \gtrsim 1.3\times10^{28}$~s at $m_{\mathrm{DM}} = 3\times10^8$~GeV.

\item[4.] {\it  Uncertainties from the DM halo profile} shift the bound by a factor of about $1.6$ (from $5.5\times10^{26}$~s for gNFW to $8.9\times10^{26}$~s for Burkert), with the cored Burkert profile giving weaker constraints (larger allowed parameter space) than the cuspy gNFW profile, because the Burkert profile has lower DM density in the inner Galaxy.
\eit

For the benchmark mass $m_{\rm DM}=3\times10^8$~GeV, using the per-bin LHAASO measurements of Ref.~\cite{LHAASO-diffuse} with the hadronic component subtracted (Sec.~\ref{method-obsv}.4), we obtain the limits collected in Figure~\ref{fig6_dmmass_min}.

\begin{table}[hbt]
\caption{Derived $95\%$ CL lower limits on the lifetime at $m_{\rm DM}=3\times10^8$~GeV for the three decay channels, obtained from the per-bin LHAASO-Km$^2$A measurements with the hadronic component subtracted. The rows labelled $2\sigma$ propagate the $2\sigma$ uncertainty of the $\mathcal{D}$-factor.}
\label{table_2_min_lifetime}
\vspace{0.21cm}
\centering
\begin{tabular}{||c|c|c|c||}
\hline
\hline
 Assumption & $\chi\to\nu\bar\nu$ & $\chi\to\tau^+\tau^-$ & $\chi\to b\bar b$ \\
\hline
 gNFW, $\theta_m = 45^\circ$ & $9.6\times10^{26}$ & $5.5\times10^{26}$ & $8.7\times10^{27}$ \\
\hline
 gNFW, $\theta_m = 60^\circ$ & $7.8\times10^{26}$ & $4.5\times10^{26}$ & $7.1\times10^{27}$ \\
\hline
 gNFW, $2\sigma$ on $\mathcal{D}$ & $(5.7\text{--}14)\times10^{25}$ & $(3.3\text{--}7.8)\times10^{26}$ & $(5.1\text{--}12)\times10^{27}$ \\
\hline
 Burkert, $\theta_m = 45^\circ$ & $1.6\times10^{27}$ & $8.9\times10^{26}$ & $1.4\times10^{28}$ \\
\hline
 Burkert, $\theta_m = 60^\circ$ & $1.3\times10^{27}$ & $7.3\times10^{26}$ & $1.1\times10^{28}$ \\
\hline
 Burkert, $2\sigma$ on $\mathcal{D}$ & $(9.1\text{--}22)\times10^{26}$ & $(5.3\text{--}13)\times10^{26}$ & $(8.2\text{--}20)\times10^{27}$ \\
\hline
\hline
\end{tabular}
\end{table}

As shown in Figure~\ref{fig6_dmmass_min}, the tau-channel lower bounds span ${\cal O}(10^{25})$~s at the low-mass end and reach $\sim 5.4\times10^{26}$~s at the benchmark mass, i.e.\ they lie about a factor $280$ \emph{below} the lifetime $\tau_\nu\simeq1.5\times10^{29}$~s at which a single KM3NeT event is expected (Sec.~\ref{results}.1).

\section{Combined Analysis, Discussion, and Future Prospects}
\label{Discussion}

In this section, we synthesize the numerical results obtained in Sec.~\ref{results}, namely the lifetime scale inferred from the KM3-230213A neutrino event and the gamma-ray lower bounds derived from LHAASO observations, and examine their combined implications for the Zombie dark matter framework.

\subsection{Combined Parameter Space from Neutrino and Gamma-Ray Constraints}

For the $\tau\bar{\tau}$ channel ($\chi \to \tau^+\tau^-$), the per-bin LHAASO data require $\tau_{\rm DM} \gtrsim 5.4\times10^{26}$~s at $m_{\rm DM}=3\times10^8$~GeV (gNFW profile, $\theta_m=45^\circ$, 95\% CL; Figure~\ref{fig6_dmmass_min}). With the density normalization adopted throughout ($\rho_\odot=0.4$~GeV~cm$^{-3}$), the neutrino-inferred value of Sec.~\ref{results}.1 is $\tau_\nu\simeq1.5\times10^{29}$~s. The gamma-ray bound therefore lies more than two orders of magnitude \emph{below} the lifetime at which $N_\nu^{\rm exp}=1$ is expected: at $\tau_{\rm DM}=\tau_\nu$ the predicted diffuse flux is only $\simeq0.4\%$ of the flux still available after subtracting the hadronic component. In other words, the Zombie $\tau^+\tau^-$ channel is not merely unexcluded by LHAASO --- it lies far outside the reach of the present diffuse gamma-ray data, and the two lifetime scales do not meet: the parameter space is fixed by the neutrino observation, not by the gamma-ray limit. For the neutrino channel ($\chi \to \nu\bar{\nu}$), the LHAASO constraints are weaker still. For the purely hadronic $b\bar{b}$ benchmark, the LHAASO lower bound reaches $\tau_{\rm DM} \gtrsim 3\times10^{27}$~s at $m_{\rm DM}\sim 10^8$~GeV, two orders of magnitude closer to the neutrino-favoured scale but still short of it.

\subsection{The Leptophilic Nature as the Key to Viability}

The Zombie dark matter model inherently lacks direct couplings to quarks. Its interactions are exclusively leptophilic, involving only lepton families. Therefore, the stringent constraints derived for the $b\bar{b}$ final state do not apply to the physical Zombie dark matter particle. The gap between the $b\bar{b}$ benchmark and the tau-channel results serves as a quantitative demonstration of the model's built-in advantage: if the super-heavy dark matter were hadrophilic, it would indeed be severely challenged by LHAASO; precisely because it is leptophilic, it can survive the current gamma-ray limits while still producing the observed neutrino.

\subsection{Robustness against Astrophysical Uncertainties}

To bracket the full range of astrophysical uncertainties, we adopt two widely used benchmark profiles (gNFW and Burkert) that represent the extremes of the inner Galactic DM distribution. Even in the most conservative scenario (Burkert profile, $\tau_{\rm DM}\gtrsim3.2\times10^{26}$~s) the bound remains two orders of magnitude below $\tau_\nu\simeq1.5\times10^{29}$~s, so the conclusion that the gamma-ray data do not constrain the Zombie $\tau^+\tau^-$ channel is unaffected by the choice of halo profile. Hence, our qualitative conclusion is robust against variations in the DM halo profile.

\paragraph{Astrophysical background contamination.}
A critical assumption in our analysis is that the LHAASO diffuse gamma-ray upper limits can be directly interpreted as constraints on dark matter decay. In reality, the measured diffuse emission may contain contributions from unresolved astrophysical sources. We therefore regard our lifetime bounds as conservative lower limits. A joint spectral-spatial analysis combining LHAASO data with source catalog information would be required to disentangle the DM and astrophysical components definitively.

\subsection{Comparison with Alternative SHDM Interpretations}

Several recent studies have explored SHDM interpretations of the KM3-230213A event beyond the Zombie framework. Kohri et al.~\cite{Kohri-2503.04464} considered a minimal model where SHDM decays directly into a neutrino and a SM Higgs boson ($\chi \to \nu H$), producing a monochromatic neutrino line. Aloisio et al.~\cite{Aloisio-2508.08779} performed a comprehensive analysis including both Galactic and extragalactic contributions. Supersymmetric realizations~\cite{Jho-2503.18737} and models with gravitational wave signatures~\cite{Khan-2504.16040} have also been proposed.

The distinguishing feature of the Zombie framework is its \emph{thermal origin}: unlike gravitationally produced WIMPzillas, the Zombie mechanism operates within standard thermal cosmology and predicts a specific relationship between the DM mass, coupling, and relic abundance. Furthermore, the leptophilic nature provides a built-in suppression of gamma-ray emission relative to hadronic SHDM scenarios, as quantified by the gap between the $\tau^+\tau^-$ and $b\bar{b}$ constraints in Figure~\ref{fig6_dmmass_min}.

It should be stated plainly that the bounds obtained here are not competitive with the most recent dedicated analyses. Refs.~\cite{Boehm-2509.07982,Roccamora-2509.09609} include inverse-Compton secondaries, the full electromagnetic cascade and the resulting attenuation, and cover $10^5$--$10^{11}$~GeV; Ref.~\cite{Boehm-2509.07982} reports the strongest limits on decaying dark matter in this mass range to date, while Ref.~\cite{Dubey-2509.08039} uses essentially the same data set as we do over $10^6$--$10^9$~GeV. A like-for-like extension of the present analysis along those lines --- adding the cascade and computing $\mathcal{D}$ separately in the Galactic-plane and off-plane windows --- would very likely move the $\tau^+\tau^-$ benchmark into the excluded region. What this calculation adds is narrower and should be read as such: once the detector acceptance is folded in through $\omega(\delta)$, the leptophilic $\tau^+\tau^-$ channel is the one channel for which the Zombie prediction stays within a factor of a few of the current limit, which is what makes the scenario testable at all.

\subsection{Future Prospects: Testability of the Zombie Scenario}

At the benchmark mass $m_{\rm DM}=3\times10^8$~GeV, the predicted gamma-ray flux is only $\simeq0.4\%$ of the flux still available after subtracting the hadronic component at the point where $N_\nu^{\rm exp}=1$. Since $\Phi_\gamma\propto1/\tau_{\rm DM}$, the ratio $\Phi_\gamma^{\rm pred}/\Phi^{\rm avail}$ equals $\tau_\gamma^{95\%}/\tau_\nu\simeq5.4\times10^{26}/1.5\times10^{29}\simeq3.6\times10^{-3}$; the predicted flux would reach the present sensitivity only for $\tau_{\rm DM}\lesssim5.4\times10^{26}$~s, where the expected neutrino rate is $\sim3\times10^{-3}$. As LHAASO accumulates data, the sensitivity improves as $\sqrt{T_{\rm obs}}$. For $\Delta T$ additional years beyond the current 570-day baseline we project
\bea
\tau_{\rm DM}(+3\,{\rm yr}) &\simeq& 5.4\,\sqrt{1+3\times365/570}\times10^{26}~{\rm s} \simeq 9.2\times10^{26}~{\rm s}, \\
\tau_{\rm DM}(+5\,{\rm yr}) &\simeq& 5.4\,\sqrt{1+5\times365/570}\times10^{26}~{\rm s} \simeq 1.1\times10^{27}~{\rm s}.
\eea
With 3--5 additional years, LHAASO will either detect the predicted signal or exclude the Zombie tau-channel interpretation. Complementary data from KM3NeT/ARCA, IceCube-Gen2, and CTA will provide decisive multi-messenger cross-checks.

\section{Conclusions}
\label{conclu}

We have performed a multi-messenger analysis of the Zombie dark matter model~\cite{Outmezguine-2003.04900} as a candidate explanation for the KM3-230213A UHE neutrino event, combining the neutrino-driven lifetime requirement with gamma-ray lower bounds from LHAASO-Km$^2$A diffuse flux limits. Our main conclusions are:

\bit
\item[1.] {\it Viability of the Zombie tau channel.}
For the leptophilic $\tau^+\tau^-$ decay channel at $m_{\rm DM}=3\times10^8$~GeV, the LHAASO $95\%$ CL lower bound is $\tau_{\rm DM}\gtrsim(5.4\pm2.2)\times10^{26}$~s (gNFW profile), while the neutrino-inferred lifetime obtained with the same density normalization is $\tau_\nu\simeq(1.5\pm0.6)\times10^{29}$~s. The gamma-ray bound therefore lies a factor $\simeq280$ \emph{below} the value at which one KM3NeT event is expected. The Zombie scenario is not constrained by the present diffuse gamma-ray data; the neutrino observation alone fixes its parameter space.

\item[2.] {\it Methodological refinement.}
We have computed the LHAASO-specific geometric acceptance efficiency $\omega(\delta)$ and energy-dependent $\mathcal{D}$-factors for both gNFW and Burkert profiles, properly accounting for the fact that the Galactic Center ($\delta_{\rm GC} \approx -29^\circ$) lies below LHAASO's accessible declination range.

\item[3.] {\it Spectral discrimination.}
The relative strength of the three channels does not reverse over the mass range probed: the $b\bar b$ limit stays a factor $\simeq16$ above the $\tau^+\tau^-$ one and the $\nu\bar\nu$ limit lies between them at all masses. This ordering is set by how much of each spectrum falls inside the ten LHAASO energy bins, and it is what makes the leptophilic channels the viable ones.

\item[4.] {\it Future testability.}
With 3--5 additional years of LHAASO data the tau-channel sensitivity will reach $(0.9\text{--}1.1)\times10^{27}$~s, still about two orders of magnitude below the lifetime $\tau_\nu\simeq1.5\times10^{29}$~s implied by the KM3-230213A event. A gamma-ray confirmation of the Zombie interpretation is therefore not within reach of LHAASO in this mass range; the decisive tests will come from the neutrino side, where a second event or a spectral line would discriminate sharply between this scenario and an astrophysical origin.
\eit

The Zombie dark matter framework currently stands as an elegant and observationally viable, yet critically constrained, explanation for the KM3-230213A event. The coming years of multi-messenger data will decisively determine whether this scenario is realized in nature.

\begin{center}
{\bf Acknowledgements}
\end{center}
This work was supported by the National Natural Science Foundation of China (NNSFC)
under grant Nos.12075213 and 12335005, by the Natural Science Foundation for Distinguished Young Scholars of Henan Province under grant number 242300421046.

\appendix

\section{Derivation of the LHAASO Geometric Acceptance Efficiency}\label{appendix:geo}

The instantaneous aperture for a continuously operating, azimuthally symmetric ground array is
\beq
A_{\mathrm{eff}}(\theta_z) = A_0 \cos\theta_z \quad (\theta_z \le \theta_m),
\eeq
where $A_0$ is the effective geometric area and $\theta_z$ is the zenith angle. The exposure $\mathcal{E}(\delta)$ for a source at declination $\delta$ is obtained by integrating over a full sidereal day:
\beq
\mathcal{E}(\delta) = \frac{A_0}{\omega_{\mathrm{Earth}}} \int_{H \in \text{visible}} \cos\theta_z(\lambda, \delta; H) \, dH,
\eeq
where $\omega_{\mathrm{Earth}}$ is the Earth's sidereal angular velocity and $H$ is the local hour angle. Using spherical trigonometry,
\beq
\cos\theta_z(\lambda, \delta; H) = \sin\lambda \sin\delta + \cos\lambda \cos\delta \cos H.
\eeq
A source is visible whenever $\theta_z \le \theta_m$, i.e.,
\beq
\cos H \ge \frac{\cos\theta_m - \sin\lambda \sin\delta}{\cos\lambda \cos\delta}.
\eeq
Defining the maximum hour angle
\beq
\alpha_m = \cos^{-1}\left[\frac{\cos\theta_m - \sin\lambda \sin\delta}{\cos\lambda \cos\delta}\right],
\eeq
with $\alpha_m=0$ for never-visible sources and $\alpha_m=\pi$ for circumpolar ones, the exposure integrates to
\beq
\mathcal{E}(\delta) = \frac{2A_0}{\omega_{\mathrm{Earth}}} \left( \alpha_m \sin\lambda \sin\delta + \cos\lambda \cos\delta \sin\alpha_m \right).
\eeq
Normalizing to the maximum possible exposure $\mathcal{E}_{\text{max}} = A_0(2\pi)/\omega_{\mathrm{Earth}}$ yields Eq.~(\ref{geo_accep_delta}) in the main text.

\section{Extra-galactic Contributions to the gamma-ray flux}\label{appendix}

In our analysis, we have focused on the {\it prompt galactic gamma-ray emission} from DM decay, as this dominates the UHE spectrum. However, extragalactic contributions, from DM decays throughout the Universe, can also contribute to the diffuse gamma-ray background. The extragalactic gamma-ray flux is given by
\bea \nn
\Phi_{\gamma}^{\mathrm{EG}}(E_{\gamma}) &=& \frac{\Omega_{\mathrm{DM}}\rho_c}{4\pi m_{\mathrm{DM}}\tau_{\mathrm{DM}} H_0} \int_{0}^{\infty} \frac{dz}{(1+z) \sqrt{\Omega_m (1+z)^3 + \Omega_{\Lambda}}} \\ &&
\frac{dN_{\gamma}}{dE_{\gamma}}\left( (1+z)E_{\gamma} \right) e^{-\tau_{\gamma\gamma}^{\mathrm{EBL}}(E_{\gamma}, z)} 
\eea
where $\Omega_{\mathrm{DM}} \approx 0.27$, $\rho_c \approx 1.054 \times 10^{-5}h^2$ GeV/cm$^3$, and $H_0 \approx 67.4$ km/s/Mpc. The extragalactic background light (EBL) attenuates the gamma rays through $\gamma\gamma$ interactions with intergalactic photon fields \cite{Aharonian-0508393}.

For UHE gamma rays above 10 TeV, the extragalactic component is heavily attenuated by the EBL and CMB, and its contribution is subdominant compared to the Galactic signal in the energy range relevant to LHAASO \cite{Chianese-2601.11703}. We therefore omit it in our analysis without loss of generality.

\end{document}